\pdfoutput=1
\documentclass[11pt,a4paper]{article}

\usepackage[T1]{fontenc}
\usepackage[utf8]{inputenc}
\usepackage{lmodern}
\usepackage{microtype}
\usepackage[margin=1in]{geometry}
\usepackage{amsmath,amssymb,mathtools}
\usepackage{booktabs}
\usepackage{multirow}
\usepackage{tabularx}
\usepackage{graphicx}
\usepackage{xcolor}
\usepackage{tikz}
\usetikzlibrary{arrows.meta,positioning,fit,shapes.geometric}
\usepackage{pgfplots}
\pgfplotsset{compat=1.18}
\usepackage{enumitem}
\usepackage{caption}
\usepackage{subcaption}
\usepackage[numbers,sort&compress]{natbib}
\usepackage{xurl}
\usepackage[colorlinks=true,linkcolor=blue!60!black,citecolor=blue!60!black,urlcolor=blue!60!black]{hyperref}
\usepackage[nameinlink,noabbrev,capitalise]{cleveref}

\hypersetup{
  pdftitle={Pikaia Chord: Strictly Causal Cross-Architecture Stereo Transformers for Full-Duplex Turn-Taking},
  pdfauthor={Xuanxuan Lin},
  pdfsubject={Spoken Dialogue Systems, Full-Duplex Turn-Taking, End-of-Turn Detection, Interruption Detection},
  pdfkeywords={full-duplex turn-taking, end-of-turn detection, interruption detection, TurnBench, causal stereo transformer, backchannel filtering}
}

\newcommand{\chord}{\textsc{Pikaia Chord}}
\newcommand{\turnbench}{\textsc{TurnBench}}
\newcommand{\openyap}{\texttt{OpenYap-1K}}
\newcommand{\otospeech}{\texttt{otoSpeech}}
\newcommand{\silero}{\texttt{Silero VAD 6.3}}
\newcommand{\prior}{\texttt{Pikaia-Duplex Pro v6 (C2)}}
\newcommand{\rope}{\texttt{PikaiaStereoRoPE}}
\newcommand{\alibi}{\texttt{PikaiaStereoTB}}

\newcommand{\eot}{\textsc{EOT}}
\newcommand{\intr}{\textsc{INT}}
\newcommand{\fpr}{\mathrm{FPR}}
\newcommand{\auroc}{\mathrm{AUROC}}

\newcommand{\ms}{\,\text{ms}}
\newcommand{\pp}{\,\text{pp}}
\newcommand{\kHz}{\,\text{kHz}}
\newcommand{\Hz}{\,\text{Hz}}

\title{\vspace{-1.4em}\textbf{Pikaia Chord: Strictly Causal Cross-Architecture Stereo Transformers for Full-Duplex Turn-Taking}}
\author{\textbf{Xuanxuan Lin}\\
Pikaia AI\\
\small \texttt{\href{mailto:ian@pikaia.ai}{ian@pikaia.ai}} \quad $\cdot$ \quad \texttt{\href{https://www.pikaia.ai/research/pikaia-chord/}{pikaia.ai/research/pikaia-chord/}}}
\date{December 2026}

\begin{document}
\maketitle
\vspace{-0.8em}

\begin{abstract}
We present \chord{}, a strictly causal, audio-only $48\kHz$ dual-channel turn-taking system evaluated on both tasks of Sesame \turnbench{} v1: End-of-Turn (\eot{}) and Interruption (\intr{}) detection.
\chord{} ensembles three $25\Hz$ causal stereo Transformer checkpoints across two architectures totaling $93.88\text{M}$ predictor parameters---one $10$-layer RoPE model ($27.32\text{M}$) and two $10$-layer SwiGLU ALiBi models ($33.28\text{M}$ each) with multi-scale causal dilated convolutions---blended in weighted log-odds space and coupled to a native $32\ms$ decoder clock using the released \silero{} weights.
The three predictors are trained on \openyap{} and a subset of \otospeech{} Turn 104h (the \turnbench{} training release), excluding \turnbench{} Dev and Test from gradient updates and feature normalization.
On the official held-out \turnbench{} v1 Test leaderboard (snapshot December~2, 2026; $116$ conversations with private reference annotations), \chord{} ranks \textbf{\#1 of 31 on \intr{}} ($0.991$ recall, $0.073$ FPR, $568\ms$ p50) and \textbf{\#2 of 30 on \eot{}} ($0.981$ recall, $0.066$ FPR, $634\ms$ p50), gaining $+5.4\pp$ \eot{} recall ($-2.4\pp$ FPR, $+249\ms$ p50) and $+2.6\pp$ \intr{} recall ($+2.2\pp$ FPR, $+188\ms$ p50) over our prior entry \prior{}.
Because \turnbench{} v1 allows multiple fires per positive window, we report Dev first-match counts alongside confirmation-disabled ablations: setting \texttt{confirm=0} shifts Dev \eot{} from $98.58\%$ @ $7.53\%$ to $96.22\%$ @ $6.96\%$, with $553$ of $1{,}832$ matched positive windows still firing multiple times.
Removing exact stream-close EOF emits gives $97.53\%$ @ $7.53\%$, and a $12$-cut raw $48\kHz$ prefix audit matches all $1{,}307$ cumulative regular-stream event entries with zero mismatches and zero backfill.
\end{abstract}

\section{Introduction}
\label{sec:intro}

In spoken conversation, speakers can pause while retaining the floor, listeners can acknowledge the speaker without taking a turn (``mhm'', ``yeah'', ``right''), and interruptions can overlap ongoing speech~\cite{sacks1974simplest,skantze2021turn}.
Voice systems built on fixed silence timers or half-duplex voice activity detectors (VAD) systematically misclassify both phenomena---cutting speakers off during mid-turn pauses and treating supportive backchannels as barge-ins.
Conversely, text-cascaded turn detectors incur automatic speech recognition (ASR) decoding latency and lose fine-grained prosodic and cross-channel overlap cues.

\turnbench{}~\cite{jiang2026turnbench} formalizes dual-channel turn-taking evaluation over isolated $48\kHz$ stereo conversations across two tasks: \textbf{End-of-Turn (\eot{})} detection (identifying when a speaker yields the floor without firing on mid-turn pauses) and \textbf{Interruption (\intr{})} detection (identifying when a listener takes the floor while the partner holds it, without firing on backchannels).
Each task requires strict causality---every reported timestamp $t$ may depend only on audio available at or before $t$---and ranks submissions on held-out Test recall subject to a $15\%$ false-positive rate ($\fpr$) qualification ceiling.

We introduce \chord{}, a strictly causal, audio-only $48\kHz$ dual-channel turn-taking system developed by Pikaia AI Research.
\chord{} replaces our earlier \turnbench{} submission \prior{}, sharing zero predictor-backbone weights and combining four engineering decisions:
\begin{enumerate}[leftmargin=1.5em,itemsep=0.25em]
  \item \textbf{Hindsight backchannel relabeling paired with the \turnbench{} training release.}
  We trained our three stereo predictors on \openyap{} ($906.4\text{h}$ across $1{,}465$ cached internal train/dev conversations; v2 labels for Stage~3 and two-sided isolated v3 relabeling for Stages~4--5) together with a subset of \otospeech{} (the \turnbench{} training release: $206$ training conversations with reported duration $51.5\text{h}$, plus $26$ validation conversations, speaker-disjoint from \turnbench{} Dev and Test per the dataset authors' protocol~\cite{jiang2026turnbench}).
  \turnbench{} Dev and Test were excluded from training gradients and feature-normalization statistics.
  \item \textbf{Cross-architecture causal stereo modeling ($93.88\text{M}$ predictor parameters) with log-odds fusion.}
  We ensemble three checkpoints across two independently designed $25\Hz$ causal stereo Transformer architectures: a $10$-layer Rotary Position Embedding (RoPE)~\cite{su2024roformer} model ($27.32\text{M}$, up to $40\text{s}$ window; architecture trained from scratch, final S5b initialized from S5a) and two $10$-layer SwiGLU~\cite{shazeer2020glu} ALiBi~\cite{press2022alibi} Transformers ($33.28\text{M}$ each) with multi-scale causal dilated convolutions.
  Blending outputs in weighted log-odds space improves Dev operating trade-offs across probability-scale differences among checkpoints.
  \item \textbf{End-to-end strictly causal $48\kHz \to 16\kHz \to 32\ms$ streaming commit pipeline.}
  An $8$th-order unidirectional Butterworth IIR anti-aliasing filter (evaluated in float64 and cast to FP32) feeds both an $86$-dimensional per-channel causal acoustic frontend and the released \silero{}~\cite{silero2024vad} weights.
  A causal clock alignment maps each $32\ms$ VAD tick to the latest completed $40\ms$ neural frame with zero lookahead, and stream termination emits end-of-file (EOF) closes strictly at exact $t = \mathrm{duration\_s}$ with zero past-timestamp backfill.
  \item \textbf{Diagnostic accounting under \turnbench{} v1 scoring.}
  Because \turnbench{} v1 scoring permits multiple fires per pause and credits partner-onset hits inside the positive window, headline v1 recall alone can obscure decoder behavior.
  Alongside our official held-out Test rankings (snapshot December~2, 2026)---\textbf{\#1 of 31 on \intr{}} ($0.991$ recall @ $0.073$ $\fpr$, $568\ms$ p50) and \textbf{\#2 of 30 on \eot{}} ($0.981$ recall @ $0.066$ $\fpr$, $634\ms$ p50)---we report Dev first-match per-reason counts, re-decoded ablations for selected decoder branches including confirmation-disabled (\texttt{confirm=0}) decoding, raw $25\Hz$ ensemble gold-window oracle AUROCs, conversation-level Dev resampling checks, and a $12$-cut zero-tail-exclusion prefix causality audit.
\end{enumerate}

\section{Related Work}
\label{sec:related}

\paragraph{Conversational turn-taking and acoustic projection.}
Conversation analysis established that floor transitions are coordinated through prosodic, syntactic, and interactional cues rather than silence duration alone~\cite{sacks1974simplest,skantze2021turn}.
Raux and Eskenazi~\cite{raux2012optimizing} compared fixed silence thresholds and feature-based endpointing with a decision-theoretic model of turn-taking.
Voice Activity Projection (VAP) learns to predict both speakers' future voice activity from waveform and voice-activity inputs without transcripts, and supports zero-shot turn-shift and backchannel prediction~\cite{ekstedt2022vap}.
Acoustic perturbation experiments show that VAP models use prosodic cues in these tasks~\cite{ekstedt2022prosody}.
\chord{} retains dual-channel future-VAD prediction as auxiliary supervision while adding explicit floor-claim, backchannel, hold, \eot{}, and \intr{} heads trained jointly on relabeled unannotated dialogues and human-annotated full-duplex data.

\paragraph{Turn-taking benchmarks and recent systems.}
Recent benchmarks evaluate turn-taking from complementary perspectives: \texttt{eot-bench}~\cite{livekit2025eotbench} evaluates endpointing on causal prefixes of mono user-turn audio at candidate pauses, \texttt{CoDeTT}~\cite{shen2026codett} evaluates four context-conditioned conversational actions (\texttt{Maintain}, \texttt{Stop \& Listen}, \texttt{Takeover}, \texttt{Dismiss}), TACT~\cite{shamsaie2026tact} studies intent-conditioned full-duplex evaluation, and \turnbench{}~\cite{jiang2026turnbench} benchmarks multi-domain continuous dual-channel turn-taking.
Open and commercial turn detectors span compact audio-only models (\texttt{Smart Turn v3.x}~\cite{pipecat2025smartturn}, \texttt{turn-1-mini}~\cite{p99lab2026turn1mini}), speech-language-model approaches (\texttt{Easy Turn}~\cite{li2025easyturn} for joint ASR and turn-state prediction, \texttt{VoxTurn}~\cite{xiao2026voxturn}), and stereo continuous-stream architectures (\texttt{OpenYap Turn}~\cite{openyap2026turn}, \texttt{Kuroko}~\cite{kuroko2026}).
We adapt \texttt{Kuroko}'s hindsight labeling and candidate-based end-of-turn policy~\cite{kuroko2026}; \texttt{Kuroko} credits the timing rules to \texttt{p99lab}'s \texttt{turn-1-mini} system~\cite{p99lab2026turn1mini}.
Whereas \texttt{Kuroko} pairs a single reported $\approx 14.9\text{M}$-parameter $25\Hz$ stereo backbone with $32\ms$ VAD and multi-candidate decoding, \chord{} trades a larger $3$-checkpoint cross-architecture predictor ensemble ($93.88\text{M}$ parameters) fused in log-odds space and zero-backfill stream-close EOF handling for higher Test \intr{} recall/lower \intr{} $\fpr$ and lower \eot{} p10 and high-tail p90 latency (at $+15\ms$ higher \eot{} p50 and $+11\ms$ higher \intr{} p50 in the December~2, 2026 leaderboard snapshot), while explicitly disclosing event multiplicity and confirmation-disabled trade-offs.

\paragraph{Long-context causal sequence modeling.}
The original Transformer uses positional encodings to provide self-attention with sequence-order information~\cite{vaswani2017attention}.
RoPE rotates queries and keys according to position~\cite{su2024roformer}, while ALiBi adds a distance-dependent linear bias to attention logits~\cite{press2022alibi}.
In \chord{}'s ALiBi backbones, we combine this bias with RMSNorm~\cite{zhang2019rmsnorm}, SwiGLU~\cite{shazeer2020glu}, and causal dilated convolutions.
Combining both architectures in log-odds space improves Dev operating trade-offs against the single RoPE checkpoint and alternative fusion rules evaluated in Table~\ref{tab:ens_ablation}.

\section{Training Data, Relabeling, and Leakage Accounting}
\label{sec:data}

\subsection{Stereo Corpora and Licensing}
The three stereo predictor checkpoints in \chord{} are trained on two English stereo dialogue corpora, excluding \turnbench{} Dev and Test from gradient updates and normalization estimates (the streaming commit engine additionally loads the released \silero{} weights):
\begin{itemize}[leftmargin=1.5em,itemsep=0.25em]
  \item \textbf{\openyap{}}~\cite{openyap2026} is a DUA-gated corpus of unscripted two-channel English conversations (license: \url{https://theagenticdatacompany.com/open-yap-1k/license}). Our cached internal train and dev subsets together contained $1{,}465$ conversations totaling $906.4\text{h}$. \alibi{}-S3b used v2 relabeling, whereas \alibi{}-S4b and \rope{}-S5b used the v3 relabeling below.
  \item \textbf{\otospeech{} Turn 104h}~\cite{otospeech2026} is the access-gated research training release for \turnbench{}~\cite{jiang2026turnbench} (dataset: \url{https://huggingface.co/datasets/otoearth/otoSpeech-full-duplex-turn-104h}; oto Speech License v1.0: \url{https://huggingface.co/datasets/otoearth/otoSpeech-full-duplex-turn-104h/blob/main/LICENSE.md}). Our subset comprised $206$ training conversations (reported training duration $51.5\text{h}$ in our project records) plus $26$ validation conversations.
  We read single-annotator labels (\texttt{annotation\_a}), mapped them through the seven-bucket \turnbench{} canonical taxonomy (where \texttt{Overlap} maps into \texttt{Turn}), and derived binary training targets separately: $\texttt{claim} = \texttt{Turn} \cup \texttt{Interruption}$, $\texttt{bc} = \texttt{Backchannel} \cup \texttt{NonContent}$, and $\texttt{voice} = \texttt{Turn} \cup \texttt{Interruption} \cup \texttt{NonFloorTakingInterruption} \cup \texttt{Backchannel} \cup \texttt{Laughter}$ (excluding \texttt{NonContent}).
  The published protocol states that the training release is speaker-disjoint from \turnbench{} Dev and Test~\cite{jiang2026turnbench}.
\end{itemize}

\subsection{Two-Sided Isolated Hindsight Backchannel Relabeling}
Naive energy or VAD segmentation of unannotated \openyap{} conversations treats brief listener acknowledgments (``yeah'', ``uh-huh'') as floor claims, teaching models to fire false \eot{}s during mid-turn pauses and false \intr{}s on backchannels.
Because training labels are computed offline (hindsight supervision does not violate inference causality), for Stage~4 (\alibi{}-S4b) and Stage~5 (\rope{}-S5b) we adapt \texttt{Kuroko}'s hindsight labeling approach~\cite{kuroko2026} using the offline rules below (our earlier \alibi{}-S3b checkpoint used v2 labels).

Speech segments are first merged with a $160\ms$ gap tolerance (minimum duration $80\ms$).
A speaker segment $[s, e]$ of duration $d = e - s$ is labeled as a backchannel (\texttt{bc}) if either condition holds:
\begin{enumerate}[leftmargin=1.5em,itemsep=0.2em]
  \item \textbf{Prior-mask duration gate:} The fraction of frames marked as backchannel by the cached upstream mask (which combined lexical heuristics and duration cues) satisfies $\mathrm{lex\_bc\_frac} \ge 0.35$ and $d \le 1.50\text{s}$, preventing long turns beginning with ``yeah, actually\ldots'' from being mislabeled; or
  \item \textbf{Two-sided self-isolation under active partner floor:} $d \le 1.00\text{s}$, the speaker is isolated on \emph{both} sides ($s - e_{\mathrm{self,prev}} \ge 1.00\text{s}$ and $s_{\mathrm{self,next}} - e \ge 1.00\text{s}$, fixing an earlier v2 defect that misclassified short post-pause turn-ending tags as backchannels), the partner is active before or within $2.00\text{s}$ prior ($s_{\mathrm{other}} \le s + 0.08\text{s}$ and $e_{\mathrm{other}} \ge s - 2.00\text{s}$), and the partner talks through or resumes within $1.00\text{s}$ after ($e_{\mathrm{other}} \ge e + 0.12\text{s}$ and $s_{\mathrm{other}} \le e + 1.00\text{s}$).
\end{enumerate}
Remaining segments become floor-claiming turns (\texttt{claim}), from which \turnbench{}-aligned targets for \texttt{hold}, \texttt{eot\_event}, \texttt{int\_event} (initial onset $[s, \min(e, s + 0.60\text{s})]$ under active partner floor; expanded during span-level training up to $27$ frames for \intr{} and $45$ frames for \eot{}), and $8$-dimensional future-VAD targets (\texttt{fvad\_self}, \texttt{fvad\_other} across $[0, 0.2)$, $[0.2, 0.6)$, $[0.6, 1.2)$, and $[1.2, 2.0)\text{s}$ where $\ge 50\%$ of frames are voiced) are derived.

\subsection{Explicit Leakage Accounting}
We document four data-usage boundaries rather than asserting an unqualified ``zero-leakage'' claim:
\begin{itemize}[leftmargin=1.5em,itemsep=0.2em]
  \item \textbf{Gradient isolation:} Neither \turnbench{} Dev nor \turnbench{} Test audio or labels enter model training gradients or input normalization statistics.
  Historical stage-restore scripts could reuse precomputed feature caches across stages, so strictly IIR-only front-end execution is verified end-to-end on the final inference and Stage~4/5 preparation paths rather than asserted retroactively for every historical cache.
  \item \textbf{Per-run checkpoint selection vs.\ cross-round design:} Within each training run, exponential moving average (EMA) checkpoints are chosen strictly by composite validation loss on \texttt{oto\_val} and \texttt{oy\_dev} (\otospeech{} weight $0.65/0.75$ for S4A/S4B and $0.55/0.70$ for S5A/S5B).
  Across development rounds, however, the $38$-conversation \turnbench{} Dev split was used iteratively to compare architectures, ensemble weights, and commit decoders, and to lock the final operating point.
  \item \textbf{Internal \openyap{} split caveat:} Our v3 relabeling script fell back to Python's salted \texttt{hash(cid) \% 80} for the internal \openyap{} train/dev partition rather than preserving an original speaker split.
  Because Stage~3 logged $1{,}438$ \openyap{} train conversations and Stage~4 logged $1{,}447$ (with S4 warm-starting from S3), minor internal \openyap{} validation overlap between S3 and S4 cannot be ruled out; the \rope{} family (S5A) was trained from scratch, with final S5b initialized from the best S5a checkpoint.
  \item \textbf{Test blindness:} Reference annotations for the $116$ \turnbench{} Test conversations are private and withheld by Sesame; our final inference run executed the locked operating point on raw $48\kHz$ Test audio without access to ground-truth annotations.
\end{itemize}

\section{System Architecture and Strictly Causal Pipeline}
\label{sec:method}

\begin{figure}[t!]
\centering
\resizebox{\linewidth}{!}{%
\begin{tikzpicture}[
  font=\footnotesize,
  node distance=5mm and 6mm,
  box/.style={draw=black!75, rounded corners=2pt, align=center, inner sep=4.5pt, minimum height=9mm, fill=gray!6},
  hi/.style={draw=blue!55!black, rounded corners=2pt, align=center, inner sep=4.5pt, minimum height=9mm, fill=blue!5},
  arr/.style={-{Stealth[length=2.2mm]}, thick, black!75}
]
\node[box, text width=22mm] (in) {\textbf{48\,kHz Stereo}\\Ch.~A \& Ch.~B};
\node[box, right=of in, text width=24mm] (iir) {\textbf{Causal IIR}\\8th-ord.\ Butt.\\$7.4\kHz$, $[::3]$};
\node[hi, above right=3mm and 7mm of iir, text width=45mm] (nn) {\textbf{25\,Hz Stereo Ensemble}\\\textbf{(93.88M params)}\\86-dim Causal Mel+Cues (50\,Hz)\\$\to$ RoPE (27.3M) + 2$\times$ ALiBi (33.3M)\\Log-Odds Blend (14 heads/spk)};
\node[box, below right=3mm and 7mm of iir, text width=45mm] (vad) {\textbf{32\,ms Native VAD Clock}\\Silero VAD 6.3 (512 samp @ 16\,kHz)\\Per-convo reset, 0 backfill};
\node[hi, right=7mm of iir, xshift=54mm, text width=36mm] (dec) {\textbf{32\,ms Commit Engine}\\$j = \lfloor 4(k+1)/5 \rfloor - 1$\\Multi-cand.\ EOT + INT\\Exact $t{=}\mathrm{dur}$ EOF};

\draw[arr] (in) -- (iir);
\draw[arr] (iir.east) -- ++(3mm,0) |- (nn.west);
\draw[arr] (iir.east) -- ++(3mm,0) |- (vad.west);
\draw[arr] (nn.east) -- ++(3mm,0) |- ([yshift=2mm]dec.west);
\draw[arr] (vad.east) -- ++(3mm,0) |- ([yshift=-2mm]dec.west);
\end{tikzpicture}%
}
\caption{End-to-end strictly causal streaming pipeline of \chord{}. Both the $25\Hz$ cross-architecture neural branch and the $32\ms$ \silero{} branch consume the same causal Butterworth IIR $16\kHz$ stereo stream. The commit engine maps each $32\ms$ tick $k$ to the most recently completed $40\ms$ neural frame $j$, guaranteeing $40\,\mathrm{ms}\,(j+1) \le 32\,\mathrm{ms}\,(k+1)$ (zero future lookahead).}
\label{fig:pipeline}
\end{figure}
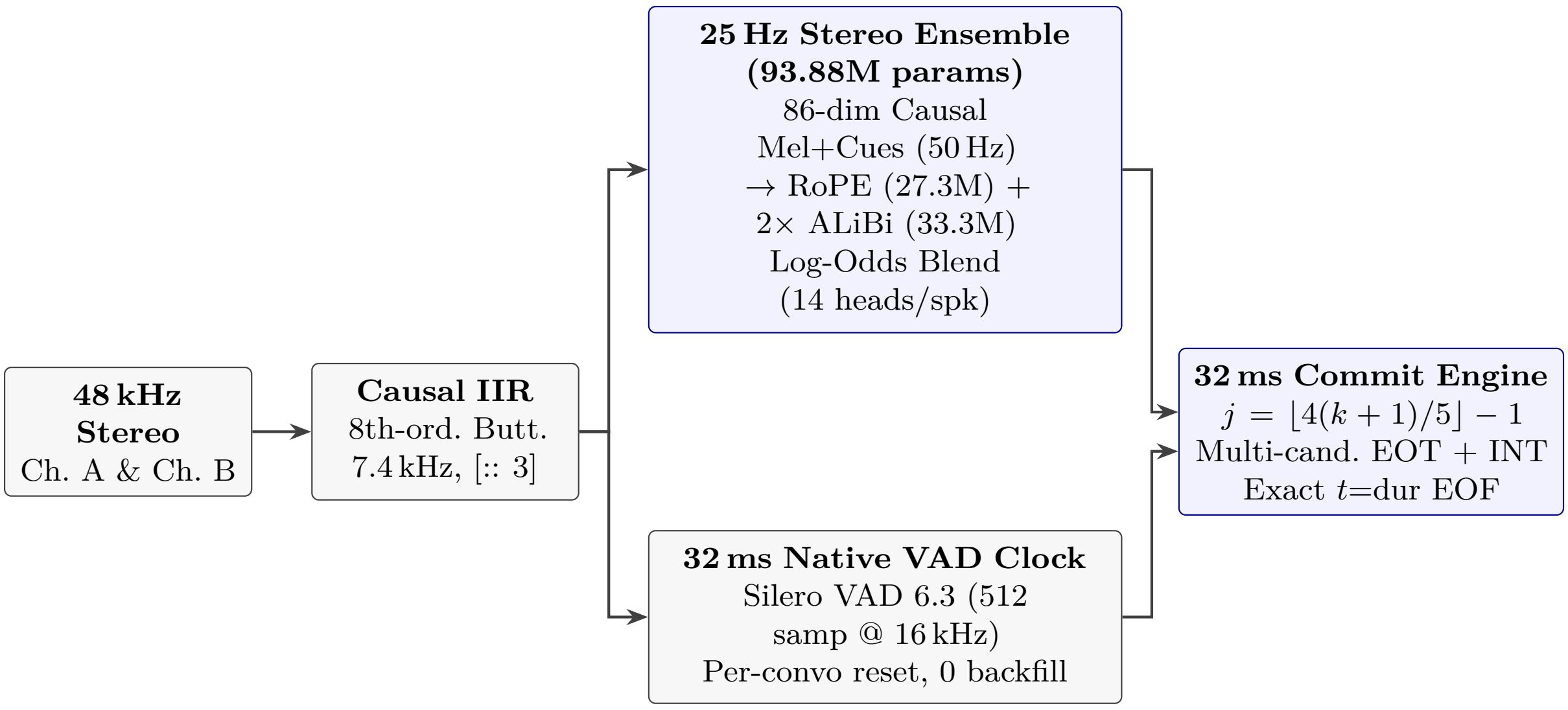

Figure~\ref{fig:pipeline} summarizes the end-to-end \chord{} pipeline.
Neural inference uses FP32 with TF32 disabled (\texttt{allow\_tf32=False}); the causal IIR filter is evaluated in float64 and cast to FP32, with zero lookahead across the pipeline.

\subsection{Strictly Causal \texorpdfstring{$48\kHz$}{48 kHz} Acoustic Front-End}
\label{sec:frontend}
Standard polyphase resampling (\texttt{resample\_poly}) applies symmetric FIR filters that introduce future lookahead.
In our final inference pipeline and confirmed Stage~4/5 feature preparation paths, we replace polyphase resampling for \emph{both} the neural branch and \silero{} with a unidirectional, zero-initial-state $8$th-order Butterworth low-pass IIR filter (cutoff $7{,}400\Hz$, computed via \texttt{scipy.signal.sosfilt} in float64 and cast to FP32) followed by phase-$0$ decimation ($[::3]$).
Each $16\kHz$ output sample $m$ depends strictly on $48\kHz$ samples $\le 3m$; Butterworth group delay shifts energy forward in time rather than peeking ahead.

From the causal $16\kHz$ stereo stream, \texttt{CausalMelFeatureExtractor} computes $86$ features per channel at $50\Hz$ ($20\ms$ hop, $320$ samples):
\begin{itemize}[leftmargin=1.5em,itemsep=0.2em]
  \item \textbf{$80$-bin causal Log-Mel spectrogram:} HTK Mel frequency scale with Slaney-style area normalization, $n_{\mathrm{fft}}=512$, $400$-sample ($25\ms$) window right-zero-padded to $512$, and $80$-sample left padding so frame $i$ reads strictly $[320i - 80,\, 320(i+1) - 1]$, followed by clamping and $(\log\mathrm{Mel} + 6.0) \times 0.2$.
  \item \textbf{$6$ causal energy and cross-channel cues:} Define $C_{a,b}(x) = \operatorname{clip}(x, a, b)$ and frame log energy $E = \ln\max(\operatorname{mean}(x^2), 10^{-8})$. Let $M_{150}$ be the $3.0\text{s}$ ($150$-frame) causal running maximum of $E$, and let $L, H$ be the natural logarithms of the linear Mel band means over bins $[0{:}24]$ and $[48{:}80]$ floored at $10^{-7}$. With first-order delta $\Delta E = 0$ on frame $0$ and partner energy $E_o$, the six channels are
  \begin{align*}
    \bigl(&0.10\,E,\;\; 0.15\,C_{-12,0}(E - M_{150}),\;\; 0.20\,C_{-10,10}(H - L), \\
          &0.25\,C_{-8,8}(\Delta E),\;\; 0.15\,C_{-12,12}(E_s - E_o),\;\; 0.10\,(H - E)\bigr).
  \end{align*}
\end{itemize}

\subsection{Cross-Architecture Stereo Transformer Ensemble}
\label{sec:models}

\begin{table}[t!]
\centering
\caption{Specifications of the two causal stereo Transformer architectures comprising the $93.88\text{M}$-parameter predictor ensemble ($27.32\text{M} + 2 \times 33.28\text{M}$, excluding released \silero{} weights). Both score speaker~1 and speaker~2 symmetrically in one batched pass $(B, 2, 14, T_{25})$ at $25\Hz$.}
\label{tab:arch}
\small
\begin{tabularx}{\linewidth}{@{}l>{\raggedright\arraybackslash}X>{\raggedright\arraybackslash}X@{}}
\toprule
\textbf{Property} & \textbf{\rope{} (Stage~5b)} & \textbf{\alibi{} (Stage~4b \& Stage~3b)} \\
\midrule
Exact parameters & $27{,}315{,}470$ ($27.32\text{M}$) & $33{,}284{,}110$ ($33.28\text{M}$) per checkpoint \\
Ensemble weight / step & $0.45$ (EMA step $1{,}000$) & $0.30$ (S4b, step $400$) + $0.25$ (S3b, step $300$) \\
Initialization & RoPE family from scratch; S5b initialized from best S5a & S3b $\to$ S4a $\to$ best S4a EMA $\to$ S4b \\
Input projection / norm & Fixed train-only $(\mu, \sigma)$ buffers ($160$ clips) & Learned $\mathrm{Linear}(86 \to 256)$ projection \\
$50\Hz \to 25\Hz$ stem & Causal $\mathrm{Conv1d}(k{=}5, \text{pad}{=}4)$ + stride-$2$ $\mathrm{Conv1d}(k{=}2)$ & $3\times$ causal depthwise-sep.\ $\mathrm{Conv1d}(k{=}5, d{=}1,2,4)$ + even/odd concat \\
Stereo fusion & $[\mathbf{h}_{\mathrm{own}}, \mathbf{h}_{\mathrm{other}}, \mathbf{h}_{\mathrm{own}}-\mathbf{h}_{\mathrm{other}}] \to d{=}512$ & 4-way $[\mathbf{h}_s, \mathbf{h}_o, \mathbf{h}_s{\odot}\mathbf{h}_o, \mathbf{h}_s{-}\mathbf{h}_o]$ + $2\times$ causal dilated conv ($d{=}1,3,9,21$; $6.72\text{s}$ stacked) \\
Backbone ($10$ layers) & Pre-LN RoPE~\cite{su2024roformer}, $d{=}512, 8\text{H}, d_{\mathrm{ff}}{=}1536$, GELU & RMSNorm~\cite{zhang2019rmsnorm} ALiBi~\cite{press2022alibi} SwiGLU~\cite{shazeer2020glu}, $d{=}512, 8\text{H}, d_{\mathrm{ff}}{=}1344$ \\
Causal attention window & $W{=}1000$ ($40.0\text{s}$ max; $50\%$-overlap window, $20\text{--}40\text{s}$ steady context) & $W{=}500$ ($20.0\text{s}$/layer, $199.6\text{s}$ $10$-layer attention lookback; $499$-frame carry streaming) \\
Training objective & $5\times$ $[0, 1.2\text{s}]$ onset-weighted BCE on \texttt{claim}/\texttt{bc} ($\mathrm{ls}{=}0.015$, \texttt{bc} $w_+{=}2.5$) + span/hold & S4b: BC-Span-Max BCE on \texttt{claim}, Floor-Claim-Onset Smooth-Max ($1.8\times$ overlap \intr{}), Pause-Span-Min on \texttt{hold}, Mel bleed aug (S3b: v2 labels) \\
Training schedule & 5A: $11\text{k}$ ($p_{\mathrm{oto}}{=}0.08$) + 5B: $1\text{k}$ ($p_{\mathrm{oto}}{=}0.22$) & 4A: $10\text{k}$ + 4B: $2\text{k}$ (best EMA step $400$) \\
\bottomrule
\end{tabularx}
\end{table}

Table~\ref{tab:arch} details our two complementary stereo Transformer architectures.
Both downsample $50\Hz$ features strictly causally to $25\Hz$ ($40\ms$/frame, latest $16\kHz$ sample $640(j+1)-1$) and output $14$ simultaneous probabilities per speaker: \texttt{voice} ($0$), \texttt{claim} ($1$), \texttt{bc} ($2$), \texttt{hold} ($3$), four \texttt{fvad\_self} horizons ($4\text{--}7$), four \texttt{fvad\_other} horizons ($8\text{--}11$), \texttt{eot\_event} ($12$), and \texttt{int\_event} ($13$).
The two families provide distinct inductive biases: \rope{} uses rotational position embeddings over a $40\text{s}$ window trained with onset-weighted frame BCE, whereas \alibi{} combines linear recency biases, multiplicative stereo interaction, and $6.72\text{s}$ of stacked multi-scale causal dilated convolutions trained with span-level objectives.

\subsection{Weighted Log-Odds Ensembling}
\label{sec:fusion}
Because checkpoints trained under different architectures and span-level vs.\ frame-level objectives operate on different probability scales (e.g., the negative-pause $90$th percentile of $1 - p_{\mathrm{hold}}$ spans $0.076$ for \alibi{}-S4b to $0.706$ for \alibi{}-S3b; Table~\ref{tab:stage_oracle}), we blend clipped probabilities $\tilde{p}_m = \operatorname{clip}(p_m, 10^{-5}, 1 - 10^{-5})$ in log-odds space rather than taking a linear probability average:
\begin{equation}
\label{eq:logit_blend}
p_{\mathrm{ens}} = \sigma\!\Bigl(0.45\,\operatorname{logit}(\tilde{p}_{\mathrm{RoPE\text{-}S5b}}) + 0.30\,\operatorname{logit}(\tilde{p}_{\mathrm{ALiBi\text{-}S4b}}) + 0.25\,\operatorname{logit}(\tilde{p}_{\mathrm{ALiBi\text{-}S3b}})\Bigr),
\end{equation}
where $\operatorname{logit}(p) = \ln\frac{p}{1-p}$ and $\sigma(\cdot)$ is the logistic sigmoid.
Table~\ref{tab:ens_ablation} reports the full same-run comparison against linear probability averaging, a two-model blend, a per-head specialized blend, and single-checkpoint \rope{}-S5b across three FPR budgets on the $576$-candidate EOT search.

\subsection{Native \texorpdfstring{$32\ms$}{32 ms} Causal Commit Decoders and Event Semantics}
\label{sec:decoder}
Both decoders step synchronously on \silero{}'s native $32\ms$ ($512$-sample at $16\kHz$) streaming clock, invoking \silero{} chunk-by-chunk with per-conversation \texttt{reset\_states()} and never calling offline \texttt{get\_speech\_timestamps}.
At tick $k$ (audio available up to $(k+1)\times 0.032\text{s}$), the decoder reads neural frame
\begin{equation}
\label{eq:clock_map}
j(k) = \left\lfloor \frac{4(k+1)}{5} \right\rfloor - 1,
\end{equation}
which satisfies $40\,\mathrm{ms}\,(j(k)+1) \le 32\,\mathrm{ms}\,(k+1)$ for all $k \ge 0$, guaranteeing $0\text{--}32\ms$ neural lag and strictly $0\ms$ lookahead (tick $k=0$ uses explicit neutral defaults before the first $40\ms$ frame finishes).
Both decoders emit event timestamps directly; we do not execute or measure downstream agent actions (such as turn takeover or re-prompting) in this offline benchmark evaluation.

\paragraph{Multi-candidate \eot{} commit decoder.}
Following the candidate-based end-of-turn policies described by \texttt{Kuroko} and \texttt{p99lab}~\cite{kuroko2026,p99lab2026turn1mini}, our \eot{} decoder tracks up to $12$ open self-speech pause candidates (opened after $\ge 2$ voiced ticks under hysteresis $\mathrm{vad\_on}=0.50, \mathrm{vad\_off}=0.40$ followed by $8$ silent ticks [$256\ms$]) and cancels an open candidate if the speaker resumes for $22$ ticks ($704\ms$) unless the partner already held the floor and remains active (\texttt{o\_in}).
Each candidate can emit up to two timestamped events, supplemented by an early-yield path and exact stream-close handling:
\begin{itemize}[leftmargin=1.5em,itemsep=0.2em]
  \item \textbf{Primary candidate commit (elapsed $\ge 21$ ticks [$672\ms$] since candidate's last voiced tick \texttt{s\_last\_v}):} Emits an \eot{} timestamp when (a) partner floor-claim score $p_{\mathrm{claim},o} - 0.30\,p_{\mathrm{bc},o} \ge 0.22$ latches during partner onset $[5, 70]$ ticks or post-pause while partner speech remains active (\texttt{o\_claimed}), (b) partner speech duration reaches $47$ ticks ($1.504\text{s}$, \texttt{o\_pdur\_met}), (c) elapsed ticks reach the $84$-tick ($2.688\text{s}$) \texttt{deadline}, or (d) the partner already held the floor and remains active (\texttt{o\_in}, \texttt{other\_held}, $72$ ticks).
  Independently of the candidate queue, an early-yield neural path (\texttt{armed\_neural}) arms either after self vocalization ($\ge 4$ ticks) or independently whenever $p_{\mathrm{hold},s} \ge 0.55$ (even without self VAD), and fires when $1 - p_{\mathrm{hold},s} \ge 0.985$, $p_{\mathrm{eot},s} \ge 0.985$, $p_{\mathrm{bc},o} < 0.25$, and $\ge 48$ ticks since the last \eot{}, immediately disarming afterward.
  On Dev (Section~\ref{sec:ablations}), enabling \texttt{armed\_neural} advanced p10 and p50 latency ($-89.6\ms$ and $-17.0\ms$) while leaving aggregate TP and FP counts unchanged.
  \item \textbf{Candidate confirmation commit ($90$ ticks [$2.880\text{s}$] after \texttt{s\_last\_v}):} An eligible open candidate that has already emitted a primary commit and has not been canceled can emit a confirmation \eot{} at $90$ ticks after its last voiced tick \texttt{s\_last\_v} (brief self-resumption below the $22$-tick cancel threshold does not cancel the candidate, so timing is measured from \texttt{s\_last\_v} rather than continuous post-commit silence).
  Because disabling confirmation (\texttt{confirm=0}) still permits multiple emits within the same gold window from separate candidates or \texttt{armed\_neural} ($553$ of $1{,}832$ matched positive windows on Dev), Section~\ref{sec:ablations} reports both primary and confirmation-disabled (\texttt{confirm=0}) results side-by-side.
  \item \textbf{Zero-backfill stream-close EOF:} Under \turnbench{}'s annotation rules~\cite{jiang2026turnbench}, each speaker's final turn in a recording is a gold \eot{} positive.
  If an open uncommitted candidate remains when the audio stream closes, our decoder emits an explicit stream-close event strictly at exact $t = \mathrm{duration\_s}$ ($0.0\ms$ past backfill), rather than backfilling onto an earlier tick.
\end{itemize}

\paragraph{\intr{} commit decoder.}
The \intr{} decoder tracks partner floor possession (partner VAD unit $\ge 8$ ticks, within $28$ ticks [$896\ms$] of partner's last voiced tick, or $p_{\mathrm{hold},o} \ge 0.65$) and commits an interruption subject to a $20$-tick ($640\ms$) minimum gap via three branches: (1) $0.75\,p_{\mathrm{claim},s} + 0.25\,p_{\mathrm{int},s} - 0.50\,p_{\mathrm{bc},s} \ge 0.60$ within $[8, 56]$ ticks of self onset (\texttt{claim\_sc}) or (2) self speech persisting $\ge 47$ ticks ($1.504\text{s}$, \texttt{sustained}), both of which can reuse the partner-floor status latched at self speech onset (which may also update during the first $8$ ticks of a self speech unit); and (3) $p_{\mathrm{claim},s}$ crossing upward past $0.94$ while self is active (\texttt{claim\_rise}), which requires the partner to hold the floor at the current tick and can fire again within the same self speech unit.

\section{Experiments, Official Evaluation, and Diagnostics}
\label{sec:experiments}

All predictions are generated end-to-end from raw $48\kHz$ FLAC audio in our recorded inference environment (\texttt{Python~3.11.13}, \texttt{PyTorch~2.7.1+cu128}, \texttt{SciPy~1.17.1}, and \silero{}, JIT SHA-256 prefix \texttt{07b3e9d4}) with \texttt{allow\_tf32=False}.
Both Dev ($38$ conversations, $438.45\,\text{min}$) and Test ($116$ conversations, $1{,}371.93\,\text{min}$) files pass official \texttt{python -m turnbench.check} for required files (\texttt{predictions-dev.json}, \texttt{predictions-test.json}), with optional per-frame probability files (\texttt{probs-eot.json}, \texttt{probs-int.json}) omitted.

\subsection{Official Held-Out \turnbench{} v1 Test Results}
\label{sec:official_test}

\begin{table}[t!]
\centering
\caption{Official \turnbench{} v1 Test leaderboard snapshot (December~2, 2026, extracted from the interactive leaderboard payload at \url{https://turnbench.sesame.com}; $116$ Test conversations with private reference annotations, $\fpr \le 0.15$ qualification ceiling, ranked by Test recall). Public baseline Test metrics come from Sesame's released baseline results file (\url{https://github.com/SesameAILabs/turnbench/blob/main/results/leaderboard-test.json}; \texttt{NR}: rank not extracted from snapshot; \texttt{N/A}: no \intr{} score reported). \chord{} Dev scores under \turnbench{} v1 are shown in the bottom row for comparison.}
\label{tab:leaderboard}
\footnotesize
\setlength{\tabcolsep}{3.5pt}
\resizebox{\linewidth}{!}{%
\begin{tabular}{@{}lcccc@{\hspace{8pt}}cccc@{}}
\toprule
& \multicolumn{4}{c}{\textbf{End-of-Turn (\eot{}, 30 systems)}} & \multicolumn{4}{c}{\textbf{Interruption (\intr{}, 31 systems)}} \\
\cmidrule(lr){2-5}\cmidrule(lr){6-9}
\textbf{System} & \textbf{Rk} & \textbf{Rec.} & \textbf{FPR} & \textbf{p50} & \textbf{Rk} & \textbf{Rec.} & \textbf{FPR} & \textbf{p50} \\
\midrule
\textbf{\chord{} (Ours, Test)} & \textbf{\#2} & \textbf{0.981} & \textbf{0.066} & 634 & \textbf{\#1} & \textbf{0.991} & \textbf{0.073} & 568 \\
\texttt{Kuroko}~\cite{kuroko2026} & \#1 & 0.983 & 0.065 & 619 & \#2 & 0.989 & 0.074 & 557 \\
\texttt{OpenYap Turn}~\cite{openyap2026turn} & \#3 & 0.978 & 0.077 & 298 & \#6 & 0.983 & 0.075 & 602 \\
\texttt{p99lab turn-1-mini}~\cite{p99lab2026turn1mini} & \#4 & 0.975 & 0.075 & 595 & \#8 & 0.973 & 0.048 & 551 \\
\texttt{Zero Runtime Echo Omni Duplex} & \#5 & 0.970 & 0.072 & 768 & \#5 & 0.984 & 0.106 & 604 \\
\texttt{Joveo BarnOwl} & \#6 & 0.969 & 0.088 & 549 & \#11 & 0.968 & 0.083 & 700 \\
\texttt{Flam flux-duplex} & \#9 & 0.954 & 0.060 & 382 & \#3 & 0.989 & 0.082 & 247 \\
\texttt{SPX-AI MicroCF} & \#14 & 0.906 & 0.079 & 678 & \#4 & 0.984 & 0.073 & 747 \\
\prior{} (prior Pikaia) & \#12 & 0.927 & 0.090 & 385 & \#12 & 0.965 & 0.051 & 380 \\
\midrule
\texttt{VAP} (oto-finetuned)~\cite{ekstedt2022vap} & \#15 & 0.845 & 0.055 & 368 & NR & 0.945 & 0.107 & 994 \\
\texttt{Smart Turn v3.1} (ONNX)~\cite{pipecat2025smartturn} & \#22 & 0.752 & 0.047 & 1{,}017 & NR & 0.107 & 0.093 & 159 \\
\texttt{Gemini 3.1 Live} & \#24 & 0.657 & 0.022 & 1{,}234 & N/A & N/A & N/A & N/A \\
\midrule
\textit{\chord{} Official Dev (38 convs)} & --- & \textit{0.986} & \textit{0.075} & \textit{644} & --- & \textit{0.997} & \textit{0.069} & \textit{561} \\
\bottomrule
\end{tabular}%
}
\end{table}

Table~\ref{tab:leaderboard} reports official held-out \turnbench{} v1 Test metrics (latency p50 in ms) from the public leaderboard's interactive data payload (\url{https://turnbench.sesame.com}, snapshot December~2, 2026) and Sesame's official baseline Test results.
\chord{} ranks \textbf{\#1 of 31 on \intr{}} ($0.991$ recall at $0.073$ $\fpr$, latency p10/p50/p90 $= 318/568/1{,}333\ms$), surpassing \texttt{Kuroko} ($0.989$ @ $0.074$, p50 $557\ms$) on both recall and $\fpr$ at $+11\ms$ higher median latency.
On \eot{}, \chord{} ranks \textbf{\#2 of 30} ($0.981$ recall at $0.066$ $\fpr$, latency p10/p50/p90 $= 207/634/1{,}011\ms$), trailing \texttt{Kuroko} ($0.983$ @ $0.065$, p10/p50/p90 $= 242/619/1{,}152\ms$ in the same leaderboard payload) by $0.002$ recall and $+15\ms$ median latency while delivering lower p10 ($-35\ms$) and lower high-tail p90 ($-141\ms$) latency.
Relative to our prior submission \prior{}, \chord{} raises Test \eot{} recall by $+5.4\pp$ while reducing $\fpr$ by $2.4\pp$ ($0.090 \to 0.066$) at $+249\ms$ higher median latency ($385 \to 634\ms$), and raises Test \intr{} recall by $+2.6\pp$ ($0.965 \to 0.991$) at $+2.2\pp$ higher $\fpr$ ($0.051 \to 0.073$) and $+188\ms$ higher median latency ($380 \to 568\ms$).

At the locked operating point, Test $\fpr$ remained below $7.5\%$ on both tasks (less than half of \turnbench{}'s $15\%$ qualification ceiling).
Relative to Dev, \eot{} $\fpr$ fell by approximately $0.93\pp$ ($0.0753 \to 0.066$, recall $0.9858 \to 0.981$) while \intr{} $\fpr$ rose by approximately $0.44\pp$ ($0.0686 \to 0.073$, recall $0.9971 \to 0.991$).

\subsection{First-Match Attribution and Selected Branch Ablations}
\label{sec:ablations}

\begin{table}[t!]
\centering
\caption{Live FP32 \turnbench{} Dev ablations for selected decoder branches ($1{,}904$ \eot{} pos / $1{,}063$ neg; $347$ \intr{} pos / $3{,}733$ neg) using the identical neural ensemble. Each row re-decodes from scratch to capture downstream state interactions. Note that \texttt{confirm=0} disables candidate confirmation only; $553$ positive \eot{} windows still receive $2+$ emits from separate candidates or \texttt{armed\_neural}.}
\label{tab:ablations}
\footnotesize
\setlength{\tabcolsep}{3pt}
\resizebox{\linewidth}{!}{%
\begin{tabular}{@{}llccccc@{}}
\toprule
\textbf{Variant} & \textbf{Task} & \textbf{Recall (TP)} & \textbf{FPR (FP)} & \textbf{p10/p50/p90 (ms)} & \textbf{Events (/min)} & \textbf{$\Delta$ vs.\ Primary} \\
\midrule
\textbf{Primary (\chord{})} & \eot{} & \textbf{0.9858} (1{,}877) & \textbf{0.0753} (80) & 170 / 644 / 1{,}202 & 12{,}198 (27.82) & Baseline \\
Drop \texttt{armed\_neural} (r7) & \eot{} & 0.9858 (1{,}877) & 0.0753 (80) & 259 / 661 / 1{,}217 & 11{,}606 (26.47) & 0 TP, 0 FP, $+17\ms$ p50 \\
Drop \texttt{other\_held} (r4) & \eot{} & 0.9858 (1{,}877) & 0.0743 (79) & 176 / 645 / 1{,}202 & 11{,}842 (27.01) & 0 TP, $-1$ FP \\
Drop \texttt{deadline} (r3) & \eot{} & 0.9853 (1{,}876) & 0.0706 (75) & 172 / 644 / 1{,}208 & 12{,}024 (27.42) & $-1$ TP, $-5$ FP \\
Drop \texttt{post\_tend} & \eot{} & 0.9848 (1{,}875) & 0.0734 (78) & 166 / 646 / 1{,}233 & 12{,}161 (27.74) & $-2$ TP, $-2$ FP \\
Stream-only (drop EOF) & \eot{} & 0.9753 (1{,}857) & 0.0753 (80) & 171 / 642 / 1{,}180 & 12{,}166 (27.75) & $-20$ TP ($-1.05\pp$) \\
\textbf{Confirmation disabled (\texttt{confirm=0})} & \eot{} & \textbf{0.9622} (1{,}832) & \textbf{0.0696} (74) & 209 / 649 / 1{,}196 & 7{,}450 (16.99) & $-45$ TP ($-2.36\pp$), $-6$ FP \\
Confirm=0 + drop EOF & \eot{} & 0.9491 (1{,}807) & 0.0696 (74) & 209 / 646 / 1{,}159 & 7{,}418 (16.92) & $-70$ TP ($-3.68\pp$), $-6$ FP \\
Lower-FPR ref.\ (\texttt{backup}) & \eot{} & 0.9853 (1{,}876) & 0.0715 (76) & 168 / 645 / 1{,}224 & 12{,}125 (27.65) & $-1$ TP, $-4$ FP \\
\midrule
\textbf{Primary (\chord{})} & \intr{} & \textbf{0.9971} (346) & \textbf{0.0686} (256) & 327 / 561 / 1{,}274 & 6{,}066 (13.84) & Baseline \\
Drop \texttt{claim\_rise} (r3) & \intr{} & 0.9914 (344) & 0.0670 (250) & 330 / 563 / 1{,}279 & 4{,}829 (11.01) & $-2$ TP ($-0.58\pp$), $-6$ FP \\
Lower-FPR ref.\ (\texttt{backup}) & \intr{} & 0.9971 (346) & 0.0627 (234) & 331 / 584 / 1{,}329 & 5{,}907 (13.47) & 0 TP, $-22$ FP, $+23\ms$ p50 \\
\bottomrule
\end{tabular}%
}
\end{table}

\begin{figure}[t!]
\centering
\begin{tikzpicture}
\begin{axis}[
  width=0.56\linewidth,
  height=4.4cm,
  xbar,
  bar width=7.5pt,
  xlabel={TurnBench Dev EOT Recall (\%)},
  xmin=94.0, xmax=99.6,
  ytick=data,
  symbolic y coords={ConfirmNoEOF, Confirm0, NoEOF, NoReason7, PrimaryDev},
  yticklabels={
    {Confirm=0 + no EOF (6.96\% FPR, 646\,ms)},
    {Confirm=0 (6.96\% FPR, 649\,ms)},
    {Stream-only, no EOF (7.53\% FPR, 642\,ms)},
    {Drop r7 (7.53\% FPR, 661\,ms; +90\,ms p10)},
    {\textbf{Primary Dev (7.53\% FPR, 644\,ms)}}
  },
  nodes near coords,
  nodes near coords align={horizontal},
  every node near coord/.append style={font=\scriptsize, /pgf/number format/fixed, /pgf/number format/fixed zerofill, /pgf/number format/precision=2},
  grid=major,
  xmajorgrids=true,
  ymajorgrids=false,
  tick label style={font=\scriptsize},
  xlabel style={font=\footnotesize},
  axis lines*=left,
  enlarge y limits=0.16
]
\addplot[fill=blue!45!gray!75, draw=blue!55!black] coordinates {
  (94.91,ConfirmNoEOF)
  (96.22,Confirm0)
  (97.53,NoEOF)
  (98.58,NoReason7)
  (98.58,PrimaryDev)
};
\end{axis}
\end{tikzpicture}
\caption{Selected \turnbench{} Dev \eot{} decoder ablations (all on the same $38$-conversation Dev split and neural ensemble; labels show FPR and median p50 latency). Dropping \texttt{armed\_neural} (r7) leaves TP/FP unchanged while adding $+17\ms$ p50 ($+89.6\ms$ p10); removing exact-EOF drops $20$ final-turn TPs; disabling candidate confirmation (\texttt{confirm=0}) yields $96.22\%$ recall at $6.96\%$ $\fpr$.}
\label{fig:ablation_bar}
\end{figure}
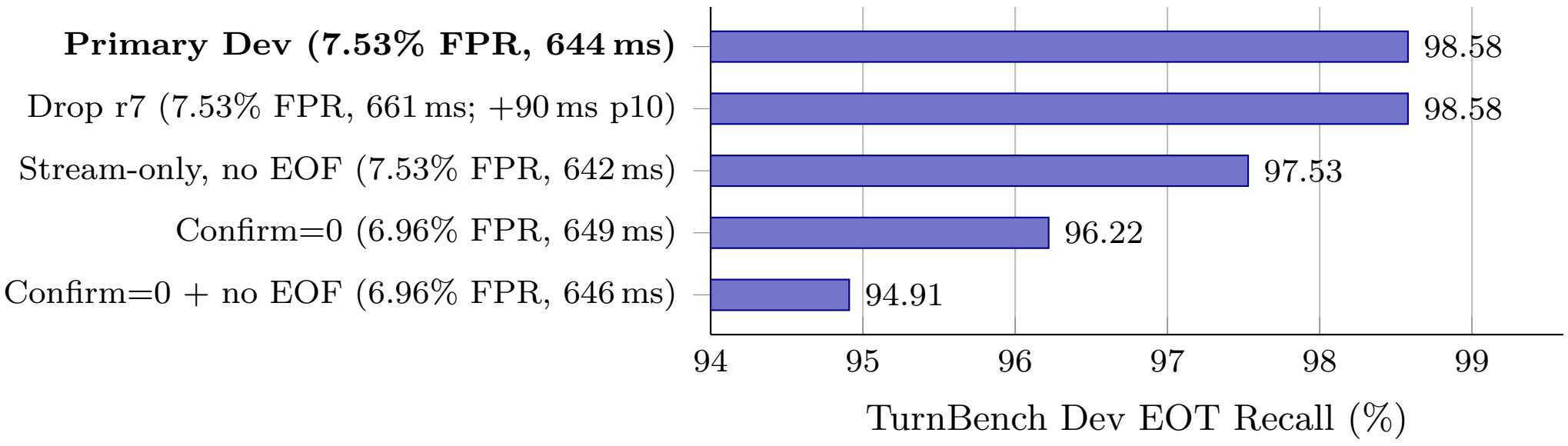

Table~\ref{tab:ablations} and Figure~\ref{fig:ablation_bar} pair first-match per-reason counts with re-decoded ablations for selected decoder branches on live FP32 Dev predictions (note that \texttt{o\_claimed}, \texttt{o\_pdur\_met}, \texttt{claim\_sc}, and \texttt{sustained} were not individually re-decoded in isolation, and first-match counts differ from net removal deltas when other branches cover the same window):
\begin{itemize}[leftmargin=1.5em,itemsep=0.2em]
  \item \textbf{First-match per-reason counts:} Of $12{,}198$ Dev \eot{} events ($15.39\%$ matched as first-TP), \texttt{o\_claimed} accounts for $4{,}984$ fires ($1{,}457$ first-TP, $60$ first-FP), \texttt{armed\_neural} for $592$ fires ($229$ TP, $2$ FP), \texttt{confirm} for $4{,}813$ fires ($100$ TP, $7$ FP), \texttt{other\_held} for $1{,}591$ fires ($33$ TP, $0$ FP), \texttt{deadline} for $181$ fires ($37$ TP, $11$ FP), \texttt{stream\_close\_eof} for $32$ fires ($20$ TP, $0$ FP), and \texttt{o\_pdur\_met} for $5$ fires ($1$ TP, $0$ FP).
  For \intr{} ($6{,}066$ fires, $5.70\%$ matched as first-TP), \texttt{claim\_sc} yields $3{,}473$ fires ($328$ TP, $224$ FP), \texttt{claim\_rise} yields $1{,}965$ fires ($18$ TP, $10$ FP), and \texttt{sustained} yields $628$ fires ($0$ TP, $22$ FP; because \texttt{sustained} was not individually ablated, we do not infer a net removal effect from its first-match count alone).
  \item \textbf{Early-yield path (\texttt{armed\_neural}):} Removing \texttt{reason=7} leaves aggregate Dev TP and FP unchanged ($1{,}877$ TP, $80$ FP), reduces $2+$-fire positive windows from $1{,}480$ to $1{,}415$, and increases p10 latency by $+89.6\ms$ ($169.6 \to 259.2\ms$) and p50 by $+17.0\ms$ ($644.0 \to 661.0\ms$).
  \item \textbf{Confirmation-disabled trade-off (\texttt{confirm=0}):} Disabling candidate confirmation cuts total Dev \eot{} events from $12{,}198$ ($27.82$/min) to $7{,}450$ ($16.99$/min), lowers $\fpr$ by $0.56\pp$ ($7.53\% \to 6.96\%$), and lowers recall by $2.36\pp$ ($98.58\% \to 96.22\%$, $-45$ net TP vs.\ $100$ first-match TPs).
  Among the $1{,}904$ positive \eot{} windows under \texttt{confirm=0}, $72$ receive zero fires, $1{,}279$ receive a single fire, and $553$ ($30.2\%$ of the $1{,}832$ matched positives) still receive $2+$ fires from separate candidates or \texttt{armed\_neural}.
  \item \textbf{Exact stream-close EOF:} Removing exact-$t{=}\mathrm{duration\_s}$ closes drops $20$ final-turn TPs ($98.58\% \to 97.53\%$) with $0$ FP change.
\end{itemize}

\subsection{Cross-Architecture Ensemble Ablation and Dev Resampling}
\label{sec:cv}

\begin{table}[t!]
\centering
\caption{Same-run cross-architecture ensemble comparison on \turnbench{} Dev ($38$ conversations, $576$-candidate EOT decoder search across three training FPR budgets: $6.5\%$, $7.5\%$, and $8.0\%$). Compares \rope{}-S5b alone (\texttt{stage5b\_solo}), two-model log-odds fusion omitting S3b (\texttt{ens\_logit\_54}), linear probability averaging (\texttt{ens\_prob\_543}), three-model log-odds fusion (\texttt{ens\_logit\_543}, selected), and per-head specialized weighting (\texttt{ens\_spec}). Within each budget, bold marks the column-best value (or ties); \texttt{ens\_logit\_543} is our selected fusion rule. Exploratory pre-lock run; final train-fold $p_{50,\mathrm{tr}}$ selector results appear in Table~\ref{tab:cv}.}
\label{tab:ens_ablation}
\footnotesize
\setlength{\tabcolsep}{3.5pt}
\resizebox{\linewidth}{!}{%
\begin{tabular}{@{}llccccc@{}}
\toprule
\textbf{Budget} & \textbf{Ensemble Variant} & \textbf{5F-OOF Rec.\ @ FPR} & \textbf{OOF FN / FP} & \textbf{5F-OOF p50} & \textbf{Worst-Fold FPR} & \textbf{500H Rec.\ @ FPR (p95)} \\
\midrule
\multirow{5}{*}{\texttt{fpr6p5}} & \texttt{stage5b\_solo} (RoPE only) & 98.21\% @ 6.96\% & 34 / 74 & 663.0\,ms & 9.27\% & 97.87\% @ 6.85\% (10.23\%) \\
 & \texttt{ens\_logit\_54} (S5b+S4b) & \textbf{98.27\%} @ 6.87\% & \textbf{33} / 73 & 658.0\,ms & 8.78\% & 97.93\% @ 6.86\% (\textbf{9.92\%}) \\
 & \texttt{ens\_prob\_543} (linear avg) & \textbf{98.27\%} @ \textbf{6.77\%} & \textbf{33} / \textbf{72} & 658.0\,ms & 8.84\% & 97.98\% @ 6.86\% (9.97\%) \\
 & \textbf{\texttt{ens\_logit\_543} (log-odds)} & \textbf{98.27\%} @ \textbf{6.77\%} & \textbf{33} / \textbf{72} & \textbf{655.0\,ms} & \textbf{8.29\%} & \textbf{98.01\%} @ 6.82\% (9.94\%) \\
 & \texttt{ens\_spec} (head-specialized) & 98.16\% @ \textbf{6.77\%} & 35 / \textbf{72} & 658.0\,ms & 8.84\% & 97.94\% @ \textbf{6.78\%} (\textbf{9.92\%}) \\
\midrule
\multirow{5}{*}{\texttt{fpr7p5}} & \texttt{stage5b\_solo} (RoPE only) & 98.37\% @ 7.34\% & 31 / 78 & 644.0\,ms & 11.22\% & 98.33\% @ 7.82\% (11.24\%) \\
 & \texttt{ens\_logit\_54} (S5b+S4b) & 98.42\% @ \textbf{7.24\%} & 30 / \textbf{77} & 638.0\,ms & \textbf{10.24\%} & 98.36\% @ \textbf{7.75\%} (\textbf{11.14\%}) \\
 & \texttt{ens\_prob\_543} (linear avg) & \textbf{98.48\%} @ 7.71\% & \textbf{29} / 82 & 638.0\,ms & 10.73\% & 98.34\% @ 7.81\% (11.30\%) \\
 & \textbf{\texttt{ens\_logit\_543} (log-odds)} & 98.37\% @ \textbf{7.24\%} & 31 / \textbf{77} & \textbf{636.0\,ms} & 10.73\% & \textbf{98.37\%} @ 7.80\% (11.30\%) \\
 & \texttt{ens\_spec} (head-specialized) & 98.32\% @ 7.43\% & 32 / 79 & 638.0\,ms & 10.73\% & 98.34\% @ 7.79\% (11.41\%) \\
\midrule
\multirow{5}{*}{\texttt{fpr8p0}} & \texttt{stage5b\_solo} (RoPE only) & 98.53\% @ 8.00\% & 28 / 85 & 659.0\,ms & 11.71\% & 98.46\% @ 8.30\% (11.64\%) \\
 & \texttt{ens\_logit\_54} (S5b+S4b) & \textbf{98.58\%} @ 8.00\% & \textbf{27} / 85 & 654.0\,ms & 11.71\% & \textbf{98.48\%} @ \textbf{8.19\%} (11.52\%) \\
 & \texttt{ens\_prob\_543} (linear avg) & 98.48\% @ 8.37\% & 29 / 89 & 636.0\,ms & 11.71\% & 98.45\% @ 8.26\% (11.58\%) \\
 & \textbf{\texttt{ens\_logit\_543} (log-odds)} & 98.53\% @ 8.00\% & 28 / 85 & \textbf{635.0\,ms} & \textbf{11.22\%} & 98.47\% @ 8.21\% (11.57\%) \\
 & \texttt{ens\_spec} (head-specialized) & 98.53\% @ \textbf{7.90\%} & 28 / \textbf{84} & 637.5\,ms & \textbf{11.22\%} & 98.45\% @ 8.23\% (\textbf{11.47\%}) \\
\bottomrule
\end{tabular}%
}
\end{table}

Table~\ref{tab:ens_ablation} reports a same-run comparison of five ensemble configurations across three FPR selection budgets ($576$-candidate EOT search; latency column shows $5$-fold OOF p50).
The trade-offs vary by budget:
(1) under \texttt{fpr6p5}, \texttt{ens\_logit\_543} matches linear averaging on 5F-OOF counts ($33$ FN / $72$ FP) while lowering worst-fold $\fpr$ ($8.84\% \to 8.29\%$), reducing 5F-OOF p50 by $3\ms$ ($-8\ms$ vs.\ \texttt{stage5b\_solo}), and achieving the highest $500$H recall ($98.01\%$ @ $6.82\%$);
(2) under \texttt{fpr7p5}, \texttt{ens\_logit\_543} trades $+2$ FN for $-5$ FP relative to linear averaging ($31/77$ vs.\ $29/82$) while achieving the lowest 5F-OOF p50 ($636.0\ms$) and highest $500$H recall ($98.37\%$);
(3) under \texttt{fpr8p0}, \texttt{ens\_logit\_543} outperforms linear averaging on both error counts ($28/85$ vs.\ $29/89$), matches \texttt{stage5b\_solo} on 5F-OOF counts ($28/85$) at $24\ms$ lower 5F-OOF p50 ($659.0 \to 635.0\ms$), and trails two-model \texttt{ens\_logit\_54} by $1$ FN ($28$ vs.\ $27$) while cutting 5F-OOF p50 by $19\ms$ ($654.0 \to 635.0\ms$) and worst-fold $\fpr$ by $0.49\pp$; \texttt{ens\_spec} attains $28/84$ ($11.47\%$ vs.\ $11.57\%$ $500$H p95 $\fpr$) under \texttt{fpr8p0} but has more FNs under \texttt{fpr6p5} and \texttt{fpr7p5}.

\begin{table}[t!]
\centering
\caption{Conversation-level Dev resampling ($5$-fold OOF and $500\times$ random $19/19$ half-splits on $38$ Dev conversations) alongside historical exploratory stage runs. Historical Stage~4 and Stage~5 L2 selectors used full-Dev $p_{50,\mathrm{full}}$ in tie-breaking; only the bottom two rows reflect the final train-fold-only $p_{50,\mathrm{tr}}$ Dev selector on live FP32 exact-EOF signals (each fold re-selects its configuration).}
\label{tab:cv}
\footnotesize
\setlength{\tabcolsep}{3pt}
\resizebox{\linewidth}{!}{%
\begin{tabular}{@{}lcccc@{}}
\toprule
\textbf{Stage / Variant (Scope)} & \textbf{EOT 5F-OOF} & \textbf{EOT 500H (p95 FPR)} & \textbf{INT 5F-OOF} & \textbf{INT 500H (p95 FPR)} \\
\midrule
Silero VAD rules (700-cand, \textit{hist.}) & 97.06\% @ 7.71\% (56 FN) & 97.33\% @ 8.31\% (11.50\%) & --- & --- \\
\alibi{}-S3b (32\,ms, \textit{hist.}) & 98.27\% @ 7.24\% & 98.11\% @ 8.02\% (11.77\%) & 99.14\% @ 7.39\% & 98.94\% @ 7.69\% \\
\alibi{}-S4b (32\,ms, \textit{hist.}) & 97.74\% @ 7.81\% & 97.72\% @ 8.06\% (11.70\%) & 99.42\% @ 7.61\% & 99.57\% @ 7.71\% \\
\rope{}-S5b Solo (L2, \textit{hist.}) & 98.53\% @ 8.37\% & 98.32\% @ 8.28\% (11.28\%) & 99.42\% @ 7.50\% & 99.43\% @ 7.75\% \\
Linear prob blend (576-cand, \textit{hist.}) & 98.48\% @ 8.37\% & 98.45\% @ 8.26\% (11.58\%) & --- & --- \\
Log-odds blend (576-cand, \textit{hist.}) & 98.53\% @ 8.00\% & 98.47\% @ 8.21\% (11.57\%) & --- & --- \\
\midrule
\textbf{Dev selector, primary budget ($p_{50,\mathrm{tr}}$ FP32)} & \textbf{98.48\% @ 7.90\%} (29 FN) & \textbf{98.48\% @ 7.99\%} (11.43\%) & \textbf{99.71\% @ 7.10\%} & \textbf{99.44\% @ 7.41\%} (10.71\%) \\
Dev selector, backup budget ($p_{50,\mathrm{tr}}$ FP32) & 98.48\% @ 7.24\% (29 FN) & 98.37\% @ 7.59\% (11.01\%) & 99.71\% @ 6.48\% & 99.40\% @ 6.58\% (9.43\%) \\
\bottomrule
\end{tabular}%
}
\end{table}

To guard against validation-fold tie-break leakage observed in earlier L2 selectors, our final Dev selector computes training-fold median latency $p_{50,\mathrm{tr}}$ strictly over training-fold TP latencies only.
Across $500$ random conversation-level $19/19$ Dev half-splits (Table~\ref{tab:cv}), $0/500$ splits exceeded the $15\%$ $\fpr$ threshold for either task (EOT p95 $\fpr = 11.43\%$, worst $5$-fold $\fpr = 11.71\%$; INT p95 $\fpr = 10.71\%$, worst $5$-fold $\fpr = 9.51\%$).
As a historical system reference on the same $32\ms$ clock (under a separate $700$-candidate search at $7.71\%$ OOF $\fpr$), tuned Silero VAD rules recorded $56$ FN ($56 \to 29$ FN, $-48.2\%$), while an alternate VAD budget at the same displayed $7.71\%$ $\fpr$ recorded $49$ FN ($49 \to 29$ FN, $-40.8\%$); because candidate grids, EOF handling, and operating $\fpr$ ($7.71\%$ vs.\ $7.90\%$) differ, we treat this as a historical system comparison rather than a controlled single-factor ablation.
We also note that the $38$ Dev conversations contain $26$ unique actors ($36/38$ validation conversations share both actors with training conversations in the final $5$-fold split); therefore, conversation-level $500$-half resampling measures candidate-family stability on Dev rather than speaker-disjoint generalization or a formal confidence interval, and per-conversation Dev $\fpr$ exhibits tail variance ($5/38$ conversations exceed $15\%$ \eot{} $\fpr$, max $40.0\%$ on conversation~\texttt{125}; $1/38$ exceeds $15\%$ \intr{} $\fpr$, $15.3\%$ on conversation~\texttt{95}).

\subsection{Single-Model Stage Progression and Full-Ensemble Oracle ROC}
\label{sec:oracle_roc}

\begin{table}[t!]
\centering
\caption{Single-model training-stage progression on \turnbench{} Dev ($1{,}904$ EOT positive / $1{,}063$ negative pauses) under the historical stage-evaluation oracle protocol ($\mathrm{EMA}(0.7)$ smoothed $25\Hz$ signals sliced via $\operatorname{round}(25t)$, positive window $[t_{\mathrm{ref}}{-}0.25\text{s}, \min(t_{\mathrm{ref}}{+}3.0\text{s}, t_{\mathrm{next}})]$, negative pause span $[\text{start}, \text{end}]$). Recall columns report empirical thresholds targeting $7.5\%$ negative-window FPR (strict $>$ over the $92.5$th negative percentile). This protocol differs in frame indexing and omits the $-0.25\text{s}$ negative pre-collar used in Table~\ref{tab:oracle}.}
\label{tab:stage_oracle}
\footnotesize
\setlength{\tabcolsep}{3.5pt}
\resizebox{\linewidth}{!}{%
\begin{tabular}{@{}llcccccc@{}}
\toprule
\textbf{Stage / Checkpoint} & \textbf{Training Configuration} & \textbf{$1{-}p_{\mathrm{hold}}$ AUC} & \textbf{R@7.5\%} & \textbf{Neg p90} & \textbf{$p_{\mathrm{eot}}$ AUC} & \textbf{$p_{\mathrm{eot}}$ R@7.5\%} & \textbf{$p_{\mathrm{claim},o}(1{-}p_{\mathrm{bc},o})$ AUC} \\
\midrule
Stage 2 (\alibi{}-S2b) & v2 labels, frame BCE & 0.9828 & 94.91\% & 0.610 & 0.9266 & 74.95\% & \textbf{0.9829} \\
Stage 3 (\alibi{}-S3b) & + Span-max objective & 0.9862 & \textbf{96.59\%} & 0.706 & \textbf{0.9764} & \textbf{94.91\%} & 0.9807 \\
Stage 4 (\alibi{}-S4b) & + v3 2-sided BC, Pause-Span-Min, bleed & \textbf{0.9869} & 96.43\% & \textbf{0.076} & 0.9753 & \textbf{94.91\%} & 0.9818 \\
Stage 5 (\rope{}-S5b) & RoPE family ($40\text{s}$), onset BCE & 0.9861 & 96.27\% & 0.142 & 0.9742 & 93.54\% & 0.9766 \\
\bottomrule
\end{tabular}%
}
\end{table}

Table~\ref{tab:stage_oracle} reports raw neural separability across our four stage checkpoints under the uniform stage-evaluation oracle protocol.
Between Stage~2 and Stage~3, direct \texttt{eot\_head} $\auroc$ rose by $+0.0498$ ($0.9266 \to 0.9764$) and recall at the empirical threshold targeting $7.5\%$ negative-window $\fpr$ rose by $+19.96\pp$ ($74.95\% \to 94.91\%$), while $1 - p_{\mathrm{hold}}$ $\auroc$ increased from $0.9828$ to $0.9862$.
Across stage checkpoints from Stage~3 to Stage~4 (where labels, span losses, augmentation, and training schedule changed jointly), $1 - p_{\mathrm{hold}}$ $\auroc$ reached $0.9869$ and the negative-window $90$th percentile of $1 - p_{\mathrm{hold}}$ fell from $0.706$ to $0.076$.
The independently trained \rope{}-S5b checkpoint reached $0.9861$ $1 - p_{\mathrm{hold}}$ $\auroc$ with a negative-window $90$th percentile of $0.142$.

\begin{table}[t!]
\centering
\caption{Full-ensemble \chord{} gold-window oracle ROC on \turnbench{} Dev ($25\Hz$ predictions indexed by frame end time $(j+1)/25$ inside gold positive vs.\ negative windows with \turnbench{}'s $-0.25\text{s}$ negative pre-collar). Recall columns report empirical thresholds targeting $5\%$, $7.5\%$, and $10\%$ negative-window $\fpr$ (strict $>$ over the $95$th, $92.5$th, and $90$th percentiles of negative-window scores; actual empirical $\fpr$ may vary slightly under score ties). Because scores peak over gold windows, this measures raw neural separability rather than a deployable threshold or \turnbench{} v2 score.}
\label{tab:oracle}
\footnotesize
\setlength{\tabcolsep}{4pt}
\resizebox{\linewidth}{!}{%
\begin{tabular}{@{}llccccc@{}}
\toprule
\textbf{Task ($n_+/n_-$)} & \textbf{25\,Hz Ensemble Signal} & \textbf{AUROC} & \textbf{R@5\%} & \textbf{R@7.5\%} & \textbf{R@10\%} & \textbf{EMA AUROC ($\alpha{=}0.7$)} \\
\midrule
\eot{} ($1{,}904 / 1{,}063$) & $1 - p_{\mathrm{hold}}$ (floor yield) & \textbf{0.9866} & 94.28\% & 96.53\% & 97.43\% & 0.9865 \\
\eot{} ($1{,}904 / 1{,}063$) & $p_{\mathrm{claim},o}(1 - p_{\mathrm{bc},o})$ & 0.9797 & 91.54\% & 94.70\% & 96.06\% & 0.9797 \\
\eot{} ($1{,}904 / 1{,}063$) & $p_{\mathrm{eot}}$ head & 0.9750 & 90.34\% & 93.96\% & 95.54\% & 0.9743 \\
\midrule
\intr{} ($347 / 3{,}733$) & $p_{\mathrm{claim}}$ head & \textbf{0.9908} & 94.52\% & 97.12\% & 99.71\% & 0.9899 \\
\intr{} ($347 / 3{,}733$) & $p_{\mathrm{claim}}(1 - p_{\mathrm{bc}})$ & 0.9890 & 92.51\% & 97.12\% & 99.71\% & 0.9880 \\
\intr{} ($347 / 3{,}733$) & $p_{\mathrm{int}}$ head & 0.9675 & 88.76\% & 90.78\% & 91.64\% & 0.9705 \\
\bottomrule
\end{tabular}%
}
\end{table}

Table~\ref{tab:oracle} reports gold-window oracle separability of the raw unsmoothed $25\Hz$ ensemble outputs before commit rules are applied: $1 - p_{\mathrm{hold}}$ reaches $0.9866$ gold-window $\auroc$ on \eot{}, and $p_{\mathrm{claim}}$ reaches $0.9908$ $\auroc$ on \intr{} ($0.9890$ with backchannel suppression, reaching $99.71\%$ recall targeting $10\%$ negative-window $\fpr$ and $100.0\%$ targeting $15\%$).

\subsection{Zero-Tail-Exclusion Prefix Causality Audit and Runtime Consistency}
\label{sec:causality}

\begin{table}[t!]
\centering
\caption{Zero-tail-exclusion raw $48\kHz$ prefix causality audit across $3$ Dev conversations $\times$ $4$ nested cut points ($12$ cuts total, comparing all regular-stream event entries up to the last complete $32\ms$ tick cumulatively across all three evaluated profiles).}
\label{tab:causality}
\footnotesize
\setlength{\tabcolsep}{4pt}
\resizebox{\linewidth}{!}{%
\begin{tabular}{@{}cccccc@{}}
\toprule
\textbf{Cut Point $t_{\mathrm{cut}}$ (s)} & \textbf{Last 32\,ms Tick} & \textbf{Max VAD Diff} & \textbf{Max FP32 Diff} & \textbf{Checked Entries (3 Convs)} & \textbf{Mismatches} \\
\midrule
200.000 (40\,s aligned) & 200.000\,s & 0.0 & $5.96 \times 10^{-7}$ & 548 (230 + 239 + 79) & \textbf{0} \\
137.370 (arbitrary) & 137.344\,s & 0.0 & $5.96 \times 10^{-7}$ & 410 (195 + 171 + 44) & \textbf{0} \\
72.011 (non-aligned) & 72.000\,s & 0.0 & $7.15 \times 10^{-7}$ & 212 (83 + 106 + 23) & \textbf{0} \\
40.032 (single window) & 40.032\,s & 0.0 & $0.0$ & 137 (54 + 75 + 8) & \textbf{0} \\
\midrule
\textbf{Total (12 cuts)} & \textbf{Zero tail excl.} & \textbf{0.0 (exact)} & \textbf{$\le 7.16 \times 10^{-7}$} & \textbf{1{,}307} & \textbf{0} \\
\bottomrule
\end{tabular}%
}
\end{table}

To audit causality without blind spots near the truncation boundary, we truncate raw $48\kHz$ FLAC waveforms for Dev conversations \texttt{20}, \texttt{21}, and \texttt{22} at four nested cut points ($200.0\text{s}$, $137.37\text{s}$, $72.011\text{s}$, and $40.032\text{s}$) and compare \emph{all} regular-stream commits $\le t_{\mathrm{last\_tick}}$ across all three profiles (\texttt{primary}, confirmation-disabled, \texttt{backup}) against full-file inference.
As summarized in Table~\ref{tab:causality}, all $1{,}307$ cumulative regular-stream event entries across the nested prefixes and three profiles match with $0$ mismatches, exact $0.0$ Silero VAD difference, and maximum FP32 probability drift $\le 7.16 \times 10^{-7}$ ($0.0$ at $40.032\text{s}$), while any stream-close EOF occurs strictly at exact $t = t_{\mathrm{cut}}$.

\paragraph{Behavioral sanity, VAD version, and batch throughput.}
Aggregate firing rates remain similar between Dev and Test: \eot{} shifts by about $+3.8\%$ ($3.81\%$ unrounded; $27.82 \to 28.88$/min; $32$ Dev and $97$ Test exact-EOF closes) and \intr{} shifts by $+11.20\%$ ($13.84 \to 15.38$/min, while per-conversation median \intr{} rate decreases from $14.45$ to $14.08$/min due to upper-tail conversations).
The submitted run used \silero{} (JIT SHA-256 prefix \texttt{07b3e9d4}).
End-to-end whole-file batch causal inference ran in $656.3\text{s}$ on Dev ($438.45\,\text{min}$, including I/O, multi-profile decoding, and $12$ truncation audits; batch RTF $\approx 0.025$) and $2{,}014.0\text{s}$ on Test ($1{,}371.93\,\text{min}$; batch RTF $\approx 0.0245$); these whole-file timings do not measure $32\ms$ online serving latency.

\section{Limitations, Availability, and Future Work}
\label{sec:limitations}

Several concrete limitations bound the scope of these results:
\begin{enumerate}[leftmargin=1.5em,itemsep=0.25em]
  \item \textbf{\turnbench{} v1 scoring and event multiplicity.}
  Our submitted operating point includes a candidate confirmation branch ($90$ ticks after \texttt{s\_last\_v}) that emits $4{,}813$ of $12{,}198$ Dev \eot{} events.
  Disabling candidate confirmation (\texttt{confirm=0}) lowers Dev \eot{} recall by $2.36\pp$ ($96.22\%$ @ $6.96\%$), yet $553$ of $1{,}832$ matched positive windows still trigger multiple times via separate candidates or \texttt{armed\_neural}.
  Evaluating a controller that strictly caps emits to one action per pause---and emitting per-frame probabilities (\texttt{probs-eot.json}, \texttt{probs-int.json}) for threshold-free \turnbench{} v2 evaluation---remains future work.
  \item \textbf{Ensemble footprint and online serving latency.}
  Running three stereo Transformers ($93.88\text{M}$ predictor parameters plus released \silero{} weights) achieves $\approx 0.025$ whole-file batch causal RTF (including I/O and multi-profile decoding), but we have not yet benchmarked per-step $32\ms$ online serving p95 latency or memory under incremental KV-cache streaming, nor compared against an equal-parameter single-architecture ensemble.
  Evaluating compact single-backbone stereo models trained from scratch under matched parameter budgets remains future work.
  \item \textbf{Language, channel, and human-agent scope.}
  Current training and evaluation cover English two-speaker recordings with isolated $48\kHz$ channels.
  Performance does not automatically transfer to single-channel mixed audio, reverberant multi-party rooms, non-English languages, or closed-loop human-agent interactions where the agent's own speech alters user timing.
  \item \textbf{Data-split and annotation caveats.}
  As disclosed in Section~\ref{sec:data}, \openyap{} internal train/dev partitioning used salted hashing rather than a verified speaker-disjoint split across stages, \otospeech{} training ingested a single annotator (\texttt{annotation\_a}), and feature-domain bleed augmentation perturbed Mel channels without recomputing all six energy cues from re-mixed waveforms.
\end{enumerate}

\paragraph{Availability and licensing.}
Both training corpora---\openyap{} (DUA: \url{https://theagenticdatacompany.com/open-yap-1k/license}) and \otospeech{} Turn 104h (dataset: \url{https://huggingface.co/datasets/otoearth/otoSpeech-full-duplex-turn-104h}; oto Speech License v1.0: \url{https://huggingface.co/datasets/otoearth/otoSpeech-full-duplex-turn-104h/blob/main/LICENSE.md})---are access-gated and are not redistributed.
Trained model weights, inference code, and raw prediction files are currently private and not publicly released; this non-commercial research report publishes non-reversible aggregate metrics, ablations, and architectural specifications under the respective data-use terms.

\section{Conclusion}
\label{sec:conclusion}

We presented \chord{}, a strictly causal $48\kHz$ dual-channel turn-taking system combining hindsight backchannel relabeling, cross-architecture $25\Hz$ RoPE and SwiGLU-ALiBi stereo Transformers ($93.88\text{M}$ predictor parameters) fused in log-odds space, and a native $32\ms$ streaming commit engine built on released \silero{} weights with zero-backfill stream-close handling.
On the official held-out \turnbench{} v1 Test leaderboard (snapshot December~2, 2026), \chord{} ranks \textbf{\#1 of 31 on Interruption detection} ($0.991$ recall @ $0.073$ $\fpr$, $568\ms$ p50) and \textbf{\#2 of 30 on End-of-Turn detection} ($0.981$ recall @ $0.066$ $\fpr$, $634\ms$ p50), with Test $\fpr$ remaining below $7.5\%$ on both tasks.
By pairing these leaderboard results with zero-tail-exclusion prefix causality audits, Dev first-match per-reason accounting, selected branch and confirmation-disabled ablations, and $25\Hz$ gold-window oracle diagnostics, this technical report provides an auditable baseline for future non-commercial full-duplex turn-taking research.

\bibliographystyle{unsrtnat}
\bibliography{references}

\end{document}